\documentclass[english,aip,jcp,reprint]{revtex4-2}
\usepackage[T1]{fontenc}
\usepackage[utf8]{inputenc}
\usepackage{babel}
\usepackage{amsmath}
\usepackage{graphicx}
\usepackage{setspace}
\usepackage[pdfusetitle, bookmarks=true,  bookmarksnumbered=false, bookmarksopen=false, breaklinks=false, pdfborder={0 0 1}, backref=false, colorlinks=false]{hyperref}

\makeatletter

\usepackage[version=4]{mhchem}
\usepackage{notes2bib}

\usepackage[table]{xcolor}
 \usepackage{booktabs}
\usepackage{subcaption}

\renewcommand{\selectlanguage}[1]{}
\newcommand{\mycomment}[1]{}
\DeclareUnicodeCharacter{00B7}{\textperiodcentered}
\DeclareUnicodeCharacter{2009}{\,}

\bibnotesetup{
note-name = ,
use-sort-key = false
}

\usepackage{cleveref}
\makeatother

\begin{document}
\title{Study of nuclear quantum effects in Watson--Crick base pairs}

\author{
Milan Kunnatholy Babu}
\affiliation{Department of Chemistry, University of Helsinki, P.O. Box 55, FI-00014 University of Helsinki, Finland}
\author{Susi Lehtola}
\email{susi.lehtola@alumni.helsinki.fi}
\affiliation{Department of Chemistry, University of Helsinki, P.O. Box 55, FI-00014 University of Helsinki, Finland}

\begin{abstract}
The Watson--Crick (WC) base pairs can exist in two tautomeric forms: the normal amino-keto form, and the rare imino-enol form.
The two tautomers can interconvert through double proton transfer (DPT).
As the imino-enol tautomers have been hypothesized to contribute to spontaneous mutagenesis in deoxyribonucleic acid (DNA), DPT in WC base pairs has been investigated in a number of quantum chemical studies in the literature.
Many calculations reported within the Born--Oppenheimer (BO) approximation have found a non-negligible reverse barrier of enolization, which would open the door to DNA damage.
Yet, some studies have also considered nuclear quantum effects (NQEs), and found that NQEs can make the reverse barrier small, thereby explaining the rarity of the imino-enol tautomers.
In this work, we study DPT in DNA base pair model systems using both BO, post-BO with harmonic corrections, and non-BO calculations featuring quantum protons within the nuclear-electronic orbital (NEO) framework that is believed to afford a cost-efficient description of anharmonic NQEs.
We show that the inclusion of NQEs in the calculation reduces the reverse activation barrier of the DPT, so that the rare tautomers are metastable, in agreement with previous harmonic and path-integral studies in the literature, paving the way for further applications of NEO calculations.


\end{abstract}
\maketitle
\newcommand*\ie{{\em i.e.}}
\newcommand*\eg{{\em e.g.}}
\newcommand*\etal{{\em et al.}}
\newcommand*\citeref[1]{ref.~\citenum{#1}}
\newcommand*\citerefs[1]{refs.~\citenum{#1}}
\newcommand*\citeit[1]{\citeauthor{#1}\cite{#1}}
\newcommand*\citeitcomma[1]{\citeauthor{#1},\cite{#1}}
\newcommand*\citeitperiod[1]{\citeauthor{#1}.\cite{#1}}
\newcommand*\citeitcolon[1]{\citeauthor{#1}:\cite{#1}}

\newcommand*\Erkale{{\sc Erkale}}
\newcommand*\Bagel{{\sc Bagel}}
\newcommand*\FHIaims{{\sc FHI-aims}}
\newcommand*\LibXC{{\sc LibXC}}
\newcommand*\Orca{{\sc Orca}}
\newcommand*\PySCF{{\sc PySCF}}
\newcommand*\PsiFour{{\sc Psi4}}
\newcommand*\Turbomole{{\sc Turbomole}}

\section{Introduction \label{sec:intro}}
The canonical deoxyribonucleic acid (DNA) base pairs,\cite{Watson1953_N_737} adenine--thymine (AT) and guanine--cytosine (GC), are predominantly found in amino-keto forms under normal physiological conditions, yet rare imino-enol tautomers can emerge through double proton transfer (DPT).
\citeauthor{Watson1953_N_964}\cite{Watson1953_N_964, Watson1953_CSHSQB_123}  proposed that bases in rare tautomeric forms can mispair during replication, leading to point mutations.
\citeit{Loewdin1963_RMP_724} suggested that the rare tautomers are formed by concerted tunneling of two protons across the hydrogen bonds between the bases.
\citeit{Topal1976_N_285} gave a detailed mispairing scheme in which base pairs other than AT and GC arise through tautomerization, protonation, and anti-to-syn rotation of the base about the glycosidic bond.

Since the process is reversible, the probability of mispairing depends on the lifetime of the rare tautomers.
Conventional quantum chemistry calculations based on the Born--Oppenheimer (BO) approximation\cite{Born1927_APB_457}  have not resolved the topic of DNA mutation through base pair mispairing.
Several studies suggest that the rare tautomers cause the proposed DNA damage, at least in the case of GC.\cite{Florian1996_JACS_3010, Gorb2004_JACS_10119, Slocombe2021_PCCP_4141}

\citeit{Florian1996_JACS_3010}  identified the rare tautomers of GC as minima on the BO potential energy surface and obtained an electronic reverse barrier of ${\sim}{5}$ kcal/mol, which in their estimation would allow the rare tautomer to persist long enough for the base pair to open.
In an earlier study \citeit{Florian1994_JACS_1457} had found that the AT tautomer has no such stability, with a reverse barrier of only ${\sim}{0.2}$ kcal/mol.

The classical treatment of nuclei in these studies cannot account for nuclear quantum effects (NQEs) such as zero-point energy (ZPE), nuclear tunneling, and nuclear delocalization.
ZPE and tunneling can still be included as post-BO corrections.
\citeit{Gorb2004_JACS_10119} included full zero-point vibrational energies in the harmonic approximation and found that the rare tautomer of GC remains a minimum on the Gibbs energy surface, while that of AT does not.
The equilibrium constant obtained for tautomerization of GC is ${\sim}10^{-6}$, which exceeds the frequency of spontaneous mutations.

However, other studies conclude that the rare tautomers cannot be a source of point mutations.\cite{Brovarets2014_JBSD_127, Brovarets2014_JBSD_1474, Villani2006_CP_438}
\citeit{Brovarets2014_JBSD_127} argued that a mutagenic tautomer must be dynamically stable, i.e., the reverse barrier must exceed the zero-point energy of the vibrational mode that becomes the reaction coordinate, and must survive longer than the several nanoseconds the replication machinery needs to dissociate a base pair.
Using harmonic vibrational frequencies, they found the enol form of AT to be dynamically unstable,\cite{Brovarets2014_JBSD_127} and that of GC to have a lifetime of only ${\sim}10^{-13}$ s.\cite{Brovarets2014_JBSD_1474}

The rare tautomers have also been studied in explicit biological environments.
Quantum mechanics/molecular mechanics (QM/MM) studies in solvated DNA and in DNA bound to the  bacterial PcrA helicase showed that the environment destabilizes the rare GC tautomer.\cite{SolerPolo2019_JCTC_6984, Gheorghiu2020_IF_20190120, Winokan2023_SR_21749}
Its half-life is significantly shorter than the time required for DNA unwinding.\cite{Gheorghiu2020_IF_20190120}
Yet, the comparison of the tautomer lifetime with the biological timescale has itself been questioned, since both the forward and reverse barriers grow with strand separation.\cite{Slocombe2022_CC_144}

Several experimental studies have been carried out in this direction.
Nuclear magnetic resonance (NMR) studies detected the enol tautomers and anionic bases of  guanine--thymine (GT) mispairs, which can lead to replication errors.\cite{Kimsey2015_N_315, Szymanski2017_JACS_4326, Kimsey2018_N_195}
These observations are consistent with QM/MM simulations, which found that the formation of WC-like pairs from GT mispairs is favorable in the polymerase active site.\cite{Li2020_JACS_11183}
An X-ray crystallographic study revealed that a cytosine--adenine mispair at the same site adopts a geometry that mimics canonical base pairs, suggesting a single proton transfer within one of the bases.\cite{Wang2011_PNAS_17644}

However, these works focused on base pairs that are already mispaired.
There appears to be no experimental evidence for mutation arising through tautomerization of canonical AT and GC base pairs.\cite{Perez2010_JACS_11510}
Indeed, deuterium-induced ${}^{15}$N isotope shifts observed in an isocytosine dimer, a GC pair analogue, agree with path-integral molecular dynamics (PIMD) simulations in which no inter-base proton transfer occurs.\cite{Pohl2018_FD_331}

Since there is no direct experimental evidence, the question has been addressed mainly by computational studies, whose results depend on how the nuclei are described.
NQEs included as post-BO corrections may be inadequate in many hydrogen-bonded systems \cite{Yoo2025_JACS_36059} and proton transfer reactions.\cite{Abrantes2025_PCCP_12550}
Incorporating NQEs rigorously into DPT reaction calculations can provide insights into the stability and probability of formation of the tautomeric species.

A previous study by \citeit{Perez2010_JACS_11510} included NQEs using Car--Parrinello PIMD (CP-PIMD)\cite{Car1985_PRL_2471, Marx1996_JCP_4077, Tuckerman1996_JCP_5579} on gas-phase model systems of the AT and GC base pairs.
They concluded that the imino-enol tautomers are dynamically metastable, with lifetimes that are too short to cause DNA damage.
Path-integral umbrella sampling with ring polymer molecular dynamics (RPMD)\cite{Craig2004_JCP_3368} gave the same conclusion for isolated GC and GC in a microsolvated DNA model.\cite{Angiolari2023_JPCL_5102}

However, path-integral methods are computationally expensive.
An efficient way to include NQEs in the calculations is to describe nuclei quantum mechanically at the same level as electrons, following the approach undertaken by \citeit{Thomas1969_PR_90} on the three protons in \ce{NH3} alongside its 10 electrons with a clamped nitrogen nucleus.
Several implementations with the same underlying idea have later been introduced under various names; see \citeref{Nikkanen2026_JCP_154113} for discussion.
The term nuclear-electronic orbital (NEO) introduced by \citeit{Webb2002_JCP_4106} has become popular in chemistry.\cite{Pavosevic2020_CR_4222, HammesSchiffer2021_JCP_30901}

In this method, select nuclei are treated quantum mechanically in a non-BO fashion while fixing the positions of the rest of the nuclei, following the idea of \citeitperiod{Thomas1969_PR_90}
This method has been used in recent studies to explore DPT in the GC base pair.\cite{Hasecke2023_JCTC_8223, Motoki2025_PCCP_8898, Abrantes2025_PCCP_12550}
\citeit{Hasecke2023_JCTC_8223} studied the GC base pair model of \citeit{Perez2010_JACS_11510}
using a pair-natural orbital version of local coupled-cluster theory with singles, doubles, and perturbative triples (PNO-LCCSD(T)),
with NQEs included through NEO-Hartree--Fock (NEO-HF), which lacks electron--proton correlation.
Accounting for NQEs reduced the reverse barrier below zero.
\citeit{Motoki2025_PCCP_8898} used constrained NEO density functional theory (cNEO-DFT)\cite{Xu2020_JCP_84107
} to study the tautomerization of GC and concluded that NQEs lead to an eightfold increase in the probability of formation of the tautomer.
\citeit{Abrantes2025_PCCP_12550} studied tautomerization in canonical and methylated GC base pairs using NEO-DFT and found that NQEs lower the forward DPT barrier.
They concluded that NQEs stabilize the rare tautomer, which could facilitate point mutations.
This conclusion disagrees with the findings of the path-integral studies.\cite{Perez2010_JACS_11510, Angiolari2023_JPCL_5102}
These NEO studies considered only the GC base pair and did not comment on basis set convergence.

In this study, we explore double proton transfer in DNA base pairs using post-BO corrections and  NEO-DFT, and converge the results to the complete basis set limit.
We show that the rare tautomers are metastable, which reduces the probability of DNA damage, in agreement with the findings of \citeit{Perez2010_JACS_11510}

This paper is organized as follows.
In \cref{sec:theory} we summarize the theory behind our calculations.
We provide details of the computational methods used in this work in \cref{sec:computational-details}.
Results are presented in \cref{sec:results}, followed by a discussion in \cref{sec:discussion} and a summary and conclusions in \cref{sec:summary}.

\section{Theory}  \label{sec:theory}
In this work, we use the density functional level of theory,\cite{Hohenberg1964_PR_864, Kohn1965_PR_1133} since it provides reasonable accuracy with an affordable computational cost.
We carry out three types of calculations on the truncated AT and GC models of \citeitcolon{Perez2010_JACS_11510} BO, post-BO, and non-BO calculations.

First, the ``classical'' BO calculations are standard DFT calculations, in which all the nuclei are treated classically, while all electrons are described as quantum particles.
The total energy at every clamped nuclear configuration $\{{\bf R}_{I}\}$ is a functional of the electron density with parametric dependence on the nuclear coordinates, $E[\rho_\text{e};\{{\bf R}_I\}]$, which includes the classical nuclear repulsion energy.
The DFT calculation computes the BO potential energy surface as\cite{Hohenberg1964_PR_864, Kohn1965_PR_1133}
\begin{equation}
  \label{eq:V}
  V(\{{\bf R}_I\}) = \min_{\rho_\text{e}} E[\rho_\text{e};\{{\bf R}_I\}].
\end{equation}
This description thus ignores NQEs, and we refer to it as the ``classical'' approach for the remainder of this work.
The amino-keto and imino-enol forms are distinct local minima on this surface, which are connected by a first-order saddle point: the transition state.

Second, the post-BO calculations consider NQEs within the harmonic approximation, that is, the lowest-order Taylor expansion of the BO surface around a stationary point ${\bf R}^0$.
Simplifying the notation as $V(\{{\bf R}_I\}) \to V({\bf R})$ yields
\begin{equation}
  \label{eq:Vh}
  V({\bf R}) \approx V({\bf R}^0) + \frac 1 2 ({\bf R}-{\bf R}^0)^{\rm T} \cdot [\nabla_{\bf R} \nabla_{\bf R} V]({\bf R}^0) \cdot ({\bf R}-{\bf R}^0)
\end{equation}
as the first-order term vanishes at stationary points.
Substitution into the nuclear Schr\"odinger equation leads to a set of independent harmonic oscillators, whose frequencies $\omega_k$ are given by the square roots of the eigenvalues of the mass-weighted Hessian; the ZPE is thus $\sum_k \hbar\omega_k/2$, which depends on the masses of the nuclei.
These ZPEs are then added to the BO estimates for the reaction energies; thermal and entropic contributions are not included.
At the transition state geometry, the mode with the imaginary frequency $\omega_k$ that corresponds to the reaction coordinate is excluded from the ZPE.
For the remainder of this work, we refer to this approach as the harmonic correction.

Third, the NEO-DFT energy is given by\cite{Capitani1982_JCP_568, Gidopoulos1998_PRB_2146}
\begin{align}
  \label{eq:eneo}
E[\rho_\text{e}, \rho_\text{p};{\bf R}] =  & T_\text{s}^\text{e}[\rho_\text{e}] + T_\text{s}^\text{p}[\rho_\text{p}] +J_\text{ee}[\rho_\text{e}] + J_\text{pp}[\rho_\text{p}] \nonumber
\\
&+ J_\text{ep}[\rho_\text{e}, \rho_\text{p}]
 + E_{\text{ext}}[\rho_\text{e}, \rho_\text{p};{\bf R}]   + E_\text{xc}^\text{e}[\rho_\text{e}] \nonumber
 \\
&+ E_\text{HFx}^\text{p}[\rho_\text{p}] + E_{\text{epc}}[\rho_\text{e}, \rho_\text{p}] + V_\text{nn}({\bf R})
\end{align}
where $T_\text{s}^\text{e}$ and $T_\text{s}^\text{p}$ are the non-interacting kinetic energy terms of the electrons and the quantum protons; $J_\text{ee}$, $J_\text{pp}$, and $J_\text{ep}$ are the Coulomb interactions among the electrons, among the quantum protons, and between the electrons and quantum protons; $E_{\text{ext}}$ is the interaction of the electrons and quantum protons with the field of the classical nuclei; $E_\text{xc}^\text{e}$ and $E_{\text{epc}}$ are the electronic exchange-correlation and the electron--proton correlation functionals; $E_\text{HFx}^\text{p}$ denotes the use of Hartree--Fock exchange for the quantum protons; and $V_\text{nn}$ is the repulsion energy of the classical nuclei.

The NEO energy for a given configuration of classical nuclei is obtained analogously to \cref{eq:V} by minimizing \cref{eq:eneo} simultaneously over $\rho_\text{e}$ and $\rho_\text{p}$.
The NEO energy thus obtained includes the zero-point energy of the quantum protons variationally, including anharmonic effects, within the approximations of NEO-DFT.
These approximations include the mean-field description of the quantum protons, the approximate electron--proton correlation functional, and the neglect of the coupling between the motion of the quantum protons and that of the classical nuclei.

An inherent complication in non-BO calculations, including the presently used NEO methodology, is that the quantum protons are described by delocalized densities instead of point positions, so that only the coordinates of the classical nuclei remain as parameters of the energy; this complicates the determination of the transition state.
For a facile workflow, we evaluate all energies at the stationary points of the classical BO surface.

Classically, the saddle point is a maximum of the energy along the reaction path.
However, when ZPE is included, the maximum of the corrected energy moves along the reaction coordinate.
Locating this maximum is the essence of variational transition state theory\cite{Truhlar1980_ACR_440, FernandezRamos2007__125} (VTST) at zero temperature.
As the classical saddle point still lies on the reaction path, the harmonically corrected barriers evaluated at the classical saddle point are lower bounds to the corresponding vibrationally adiabatic barriers along the reaction path.
Similarly, the NEO calculations are carried out at the classical BO geometries, which have not been reoptimized on the NEO surface; the NEO energies of the two tautomers are thus upper bounds to the energies of the corresponding minima on the NEO surface.

In addition to NEO in its basic form, we also consider calculations that include the ZPE contributions of the classical nuclei in the NEO calculations.
We determined the ZPE corresponding to the classical nuclei by the difference between the harmonic ZPE estimate for the whole system and the ZPE estimate for the system with the masses of the classical nuclei set to $10^9$~u, which effectively freezes out their motion.
This procedure assumes that the vibrations of the quantum protons separate from those of the classical nuclei; any coupling between them is included in the contribution of the classical nuclei.
This correction, which is evaluated with the BO Hessian, was then added onto the NEO energy, yielding the harmonically corrected NEO (HC-NEO) values.

\section{Computational details} \label{sec:computational-details}

All calculations in this study are gas-phase calculations following \citeitcomma{Perez2010_JACS_11510} performed using Q-Chem 6.3,\cite{Epifanovsky2021_JCP_84801} using a (150, 590) quadrature grid and a $10^{-12}$ integrals threshold.
In order to attain comparability to other studies in the literature, solvent effects are not considered, although water is known to participate in the transfer.\cite{CeronCarrasco2009_JPCA_7892, CeronCarrasco2009_JPCA_10549}
All calculations employ amino-keto, imino-enol, and transition state geometries optimized using ORCA 6.0.0.\cite{Neese2025_WCMS_70019}
The same geometries were used to calculate the classical, harmonically corrected, and NEO values following the approach described in \cref{sec:theory}.

We use the B3LYP\cite{Becke1993_JCP_5648, Lee1988_PRB_785, Stephens1994_JPC_11623} electronic exchange-correlation functional (ORCA keyword \texttt{B3LYP\_G}).
For enhanced comparison with the results of \citeitcomma{Perez2010_JACS_11510} we also report some calculations carried out with the BLYP\cite{Becke1988_PRA_3098, Lee1988_PRB_785} functional.
Dispersion-corrected functionals were also considered at an early stage of this work, but as dispersion did not appear to result in significant changes to the barriers of our small model systems, we decided not to pursue dispersion corrections.

The NEO-DFT calculations use the epc17-2\cite{Brorsen2017_JPCL_3488, Yang2017_JCP_114113} electron--proton correlation functional, which has been fit against B3LYP, affords a good balance between accurate proton densities and energies, and which has established itself as the standard choice in the literature.\cite{Pavosevic2020_CR_4222, HammesSchiffer2021_JCP_30901}
For both base pairs, the two protons involved in the double proton transfer are handled as quantum particles, the protonic basis being centered on the classical position.

As electronic basis sets, we use the double-$\zeta$ to quadruple-$\zeta$ pc-1, pc-2, and pc-3 basis sets,\cite{Jensen2001_JCP_9113} as well as their counterparts augmented with diffuse functions, aug-pc-1, aug-pc-2, and aug-pc-3,\cite{Jensen2002_JCP_9234} respectively, all of which are optimal for the DFT level of theory.
To improve the suitability of the electronic basis sets for the NEO calculations, the basis set is uncontracted on the quantum protons, as we recently found this to lead to greatly increased precision.\cite{Nikkanen2026_JCP_154113}
The standard contracted basis sets are used on all atoms for the classical calculations.
The PB4-F1\cite{Yu2020_JCP_244123} basis set is used to describe the quantum protons.
With the uncontraction on the quantum protons, the combination of the aug-pc-3 electronic basis and the PB4-F1 protonic basis was found to afford proton affinities converged well within 0.1 kcal/mol from the B3LYP/epc17-2 complete basis set limit in \citeref{Nikkanen2026_JCP_154113}.
All basis sets were obtained from the Basis Set Exchange.\cite{Pritchard2019_JCIM_4814}

\section{Results} \label{sec:results}

\subsection{AT}
\label{sec:AT}
The reverse activation barriers for classical and harmonically corrected classical calculations for the AT base pair are compared in \cref{tab:classical-b3lyp-at}.
The classical reverse barrier is 3.34 kcal/mol with the B3LYP functional and the \mbox{aug-pc-3} basis set, which is an augmented quadruple-$\zeta$ basis set and is expected to be close to the complete basis set limit.
As expected, the value is in excellent agreement with the triple-$\zeta$ pc-2 and aug-pc-2, as well as the non-augmented quadruple-$\zeta$ pc-3 results.

With the harmonic correction, the reverse barrier decreases to 0.6--1.0~kcal/mol with the triple- and quadruple-$\zeta$ basis sets.
The barrier is slightly negative with the double-$\zeta$ pc-1 and aug-pc-1 basis sets, because the classical reverse barrier is too small compared to the basis set limit value, while the ZPE correction to the reverse barrier is similar for all studied basis sets ($-2.4$ to $-2.9$~kcal/mol).
The negative barrier would indicate that the imino-enol tautomer is no longer a minimum on the ZPE-corrected surface.
As the negative values arise only with the double-$\zeta$ basis sets, which are not expected to afford quantitative accuracy, they do not affect our conclusions.
Moreover, as discussed in \cref{sec:theory}, the value obtained with the classical saddle point geometry is only a lower bound to the vibrationally adiabatic barrier along the reaction path.

\begin{table}
\centering
\begin{tabular}{lcccccr}
\toprule
Basis set & \multicolumn{3}{c}{Classical} & \multicolumn{3}{c}{Harmonic} \\
 & TS & ET & RB & TS & ET & RB \\
\midrule
pc-1 & 11.81 & 9.13 & 2.68 & 8.90 & 9.10 & $-$0.20 \\
pc-2 & 12.72 & 9.39 & 3.33 & 10.00 & 9.36 & 0.64 \\
pc-3 & 12.70 & 9.35 & 3.35 & 9.96 & 9.31 & 0.65 \\
aug-pc-1 & 11.77 & 9.09 & 2.68 & 8.94 & 9.04 & $-$0.10 \\
aug-pc-2 & 12.65 & 9.36 & 3.29 & 9.91 & 9.25 & 0.66 \\
aug-pc-3 & 12.70 & 9.36 & 3.34 & 10.03 & 9.04 & 0.99 \\
\bottomrule
\end{tabular}
    \caption{Classical and harmonically corrected relative energies in kcal/mol for the transition state (TS), imino-enol tautomer (ET), and the reverse barrier of  enolization (RB) for the AT base pair in BO calculations with the B3LYP functional with various basis sets.}
    \label{tab:classical-b3lyp-at}
\end{table}

The barriers from NEO and HC-NEO calculations are tabulated in \cref{tab:neo-b3lyp-at}.
The NEO method gives positive reverse activation barriers that are significantly lower than the uncorrected classical values.
The further addition of harmonic corrections increases the barrier value.
After the incorporation of NQEs through a combination of NEO for the quantum protons and harmonic corrections for the remaining nuclei,  the reverse activation barrier is reduced to 1 kcal/mol or less, a significant reduction from the classical value.
The HC-NEO values change by 0.07 kcal/mol from pc-2 to pc-3.

\begingroup
\begin{table}
\centering
\begin{tabular}{lcccccc}
\toprule
Basis set & \multicolumn{3}{c}{NEO} & \multicolumn{3}{c}{HC-NEO} \\
 & TS & ET & RB & TS & ET & RB \\
\midrule
pc-1 & 8.15 & 7.46 & 0.69 & 8.85 & 7.96 & 0.89 \\
pc-2 & 7.79 & 7.40 & 0.39 & 8.35 & 7.78 & 0.57 \\
pc-3 & 7.69 & 7.37 & 0.32 & 8.23 & 7.73 & 0.50 \\
aug-pc-1 & 7.65 & 7.16 & 0.49 & 8.51 & 7.57 & 0.94 \\
aug-pc-2 & 7.75 & 7.38 & 0.37 & 8.34 & 7.72 & 0.62 \\
aug-pc-3 & 7.69 & 7.37 & 0.32 & 8.26 & 7.54 & 0.72 \\
\bottomrule
\end{tabular}
\caption{NEO and harmonically corrected NEO (HC-NEO) relative energies in kcal/mol for the transition
state (TS), imino-enol tautomer (ET), and the reverse barrier of  enolization (RB) for the AT base pair in non-BO
calculations with the B3LYP and epc17-2 functionals with various electronic basis sets.}
\label{tab:neo-b3lyp-at}
\end{table}
\endgroup

\begin{figure}
\includegraphics[width=\columnwidth]{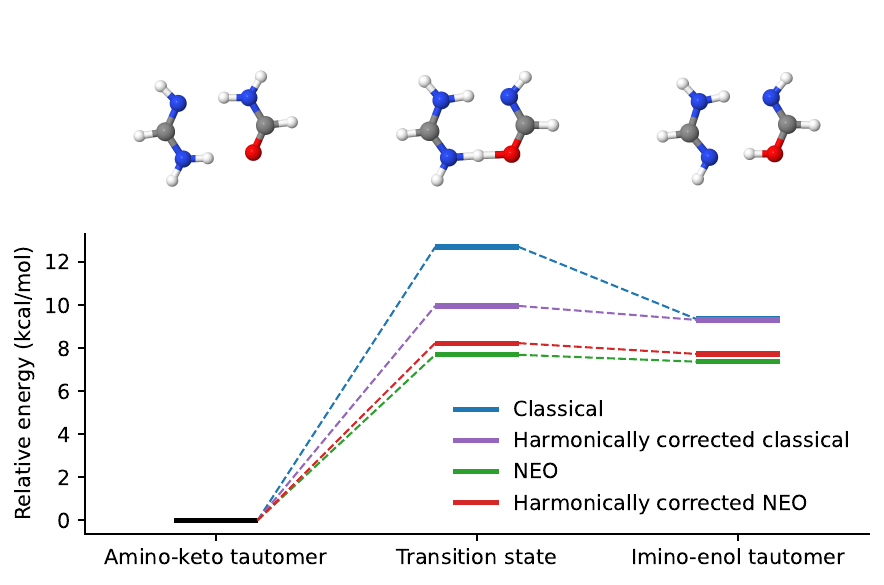}
\caption{Energy profiles for the DPT in the AT base pair obtained from classical, harmonically corrected classical, NEO, and harmonically corrected NEO calculations using the B3LYP functional with the pc-3 basis set.}
\label{fig:at_b3lyp_plot}
\end{figure}

\Cref{fig:at_b3lyp_plot} summarizes the B3LYP energy profiles for DPT with the pc-3 basis set.
We also performed calculations with the BLYP functional and the triple-$\zeta$ pc-2 basis set, which was seen above to already afford sufficiently converged results with B3LYP; these data are given in \cref{tab:classical-blyp-at}.
As with B3LYP, the addition of NQEs reduces the BLYP reverse barrier considerably.
The reverse barriers are slightly negative except for the classical calculation.
We tentatively attribute this to the larger self-interaction error of the BLYP functional, which favors delocalized electron densities.

\begin{table}
\centering
\begin{tabular}{lccr}
\toprule
 Method & TS & ET & RB \\
\midrule
Classical &11.59 & 9.27 & 2.32 \\
Harmonic & 8.79 & 9.08 & $-$0.29 \\
NEO & 6.95 & 7.17 & $-$0.22 \\
HC-NEO & 7.55 & 7.57 & $-$0.02 \\
\bottomrule
\end{tabular}
\caption{
Classical, harmonically corrected classical, NEO, and harmonically corrected NEO (HC-NEO) relative energies in kcal/mol for the transition state (TS), the imino-enol tautomer (ET), and the reverse barrier of enolization (RB) for the AT base pair calculations with the BLYP functional and the pc-2 basis set.
The NEO and HC-NEO calculations use the epc17-2 functional.}
\label{tab:classical-blyp-at}
\end{table}

\subsection{GC}
\label{sec:GC}

\begin{figure}
\includegraphics[width=\columnwidth]{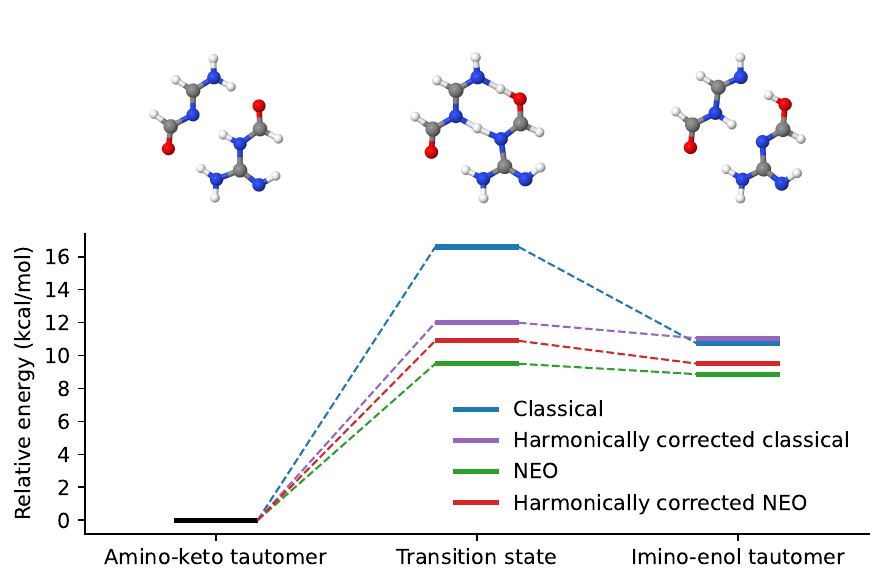}
\caption{Energy profiles for the DPT in the GC base pair obtained from classical, harmonically corrected classical, NEO, and harmonically corrected NEO calculations using the B3LYP functional with the pc-3 basis set.}
\label{fig:gc_b3lyp_plot}
\end{figure}

\Cref{tab:classical-b3lyp-gc,tab:neo-b3lyp-gc} present the calculations for the GC base pair using the same basis sets and the B3LYP and epc17-2 functionals.
The energy profiles for the DPT reaction in GC with the pc-3 basis set are given in \cref{fig:gc_b3lyp_plot}.
The overall trend in barriers remains the same as observed for AT across all four approaches.

The classical reverse barrier for GC appears to be converged to the basis set limit at 5.84 kcal/mol, the \mbox{pc-3} and \mbox{aug-pc-3} values differing by only 0.01 kcal/mol.
This value is already reached at the triple-$\zeta$ level, with good agreement between the non-augmented and augmented basis sets.
As was already seen above for AT, the double-$\zeta$ basis sets are unable to reproduce reliable classical reverse barriers for GC, \mbox{pc-1} and \mbox{aug-pc-1} giving 4.27 and 4.93 kcal/mol.

Importantly, the harmonic correction is of similar size to the classical barrier itself.
The harmonic correction decreases the reverse barrier to 0.8--0.9 kcal/mol with the triple- and quadruple-$\zeta$ basis sets.
As for AT, the double-$\zeta$ harmonically corrected reverse barrier is negative so that the imino-enol tautomer minimum vanishes, whereas the reverse barrier comes out positive with all basis sets of at least triple-$\zeta$ quality.

A fully quantum mechanical description of the transferring protons reduces the reverse barrier further to 0.6--0.9 kcal/mol at the triple- and quadruple-$\zeta$ levels.
Augmentation changes the NEO reverse barriers at these levels by at most 0.05 kcal/mol.
The reverse barriers remain below 1.65 kcal/mol at these levels upon inclusion of NQEs for the quantum protons and harmonic ZPEs for the other nuclei.
The HC-NEO values change by only 0.01 kcal/mol from pc-2 to pc-3, again suggesting convergence to the basis set limit.

We also performed calculations with the BLYP functional and the pc-2 basis set; these results are shown in \cref{tab:results-blyp-gc}.
As was already seen above for AT, the BLYP reverse barriers are lower than those of B3LYP (here by 0.7--1.5 kcal/mol), further demonstrating that the barriers are somewhat sensitive to the choice of functional.

\begingroup
\begin{table}
\centering
\begin{tabular}{lcccccr}
\toprule
Basis set & \multicolumn{3}{c}{Classical} & \multicolumn{3}{c}{Harmonic} \\
& TS & ET & RB & TS & ET & RB \\
\midrule
pc-1 & 14.63 & 10.36 & 4.27 & 10.26 & 10.63 & $-$0.37 \\
pc-2 & 16.50 & 10.66 & 5.84 & 11.76 & 10.98 & 0.78 \\
pc-3 & 16.59 & 10.75 & 5.84 & 11.99 & 11.05 & 0.94 \\
aug-pc-1 & 15.46 & 10.53 & 4.93 & 10.59 & 10.61 & $-$0.02 \\
aug-pc-2 & 16.56 & 10.75 & 5.81 & 11.96 & 11.08 & 0.88 \\
aug-pc-3 & 16.55 & 10.70 & 5.85 & - & - & - \\
\bottomrule
\end{tabular}
\caption{Classical and harmonically corrected relative energies in kcal/mol for the transition state (TS), imino-enol tautomer (ET), and the reverse barrier of  enolization (RB) for the GC base pair in BO calculations with the B3LYP functional with various basis sets.
  Harmonic corrections were not calculated with the aug-pc-3 basis set.}
    \label{tab:classical-b3lyp-gc}
\end{table}
\endgroup

\begingroup
\begin{table}
\centering
\begin{tabular}{lcccccr}
\toprule
Basis set & \multicolumn{3}{c}{NEO} & \multicolumn{3}{c}{HC-NEO} \\
& TS & ET & RB & TS & ET & RB \\
\midrule
pc-1 & 9.77 & 8.67 & 1.10 & 11.09 & 9.38 & 1.71 \\
pc-2 & 9.59 & 8.79 & 0.80 & 10.84 & 9.45 & 1.39 \\
pc-3 & 9.50 & 8.87 & 0.63 & 10.89 & 9.51 & 1.38 \\
aug-pc-1 & 9.63 & 8.60 & 1.03 & 10.84 & 9.14 & 1.70 \\
aug-pc-2 & 9.74 & 8.89 & 0.85 & 11.16 & 9.55 & 1.61 \\
aug-pc-3 & 9.41	& 8.82 & 0.59 & - & - & - \\
\bottomrule
\end{tabular}
\caption{NEO and harmonically corrected NEO (HC-NEO) relative energies in kcal/mol for the transition
state (TS), imino-enol tautomer (ET), and the reverse barrier of  enolization (RB) for the GC base pair in non-BO
calculations with the B3LYP and epc17-2 functionals with various
electronic basis sets.
Harmonic corrections were not calculated with the aug-pc-3 basis set.}
\label{tab:neo-b3lyp-gc}
\end{table}
\endgroup

\begin{table}
\centering
\begin{tabular}{lccr}
\toprule
 Method & TS & ET & RB \\
\midrule
Classical & 14.74 & 10.44 & 4.30\\
Harmonic & 10.38 & 10.60 & $-$0.22 \\
NEO & 8.53 & 8.51 & 0.02 \\
HC-NEO & 9.84 & 9.13 & 0.71 \\
\bottomrule
\end{tabular}
\caption{Classical, harmonically corrected classical, NEO, and harmonically corrected NEO (HC-NEO) relative energies in kcal/mol for the transition state (TS), the imino-enol tautomer (ET), and the reverse barrier of enolization (RB) for the GC base pair calculations with the BLYP functional and the pc-2 basis set.
  The NEO and HC-NEO calculations use the epc17-2 functional.}
\label{tab:results-blyp-gc}
\end{table}

\section{Discussion} \label{sec:discussion}

Triple-$\zeta$ basis sets are well-known in the literature to be close to the basis set limit for DFT reaction energies, and quadruple-$\zeta$ to be practically there.\cite{Jensen2002_JCP_7372, Weigend2005_PCCP_3297} 
Our classical reverse barriers show the same behaviour and hence quadruple-$\zeta$ basis sets are used for comparison in the following.


We obtain a classical AT reverse barrier of 3.35 kcal/mol with the B3LYP functional and the \mbox{pc-3} basis set.
This value is in good agreement with the 3.52 kcal/mol of \citeit{Perez2010_JACS_11510} obtained with the \mbox{def-TZVPP} basis set.
The AT model overestimates the classical reverse barrier compared to the full-base-pair reverse barriers in previous studies, which used basis sets ranging from minimal to quadruple-$\zeta$ as well as a converged plane-wave basis.\cite{Gorb2004_JACS_10119, Slocombe2021_PCCP_4141, Brovarets2014_JBSD_127, Florian1994_JACS_1457, Noguera2007_TCA_113} 

\citeit{Hasecke2023_JCTC_8223} also employed the model system of \citeitcomma{Perez2010_JACS_11510} allowing a direct comparison with their study, as well.
Our classical \mbox{B3LYP/pc-3} GC reverse barrier is 5.84 kcal/mol, which agrees with the ${\sim}6$ kcal/mol value observed in the \mbox{PNO-LCCSD(T)/cc-pVTZ} energy profile of \citeitperiod{Hasecke2023_JCTC_8223}

Some studies used the full GC base pair to estimate reverse barriers.\cite{Gorb2004_JACS_10119, Florian1996_JACS_3010, Slocombe2021_PCCP_4141, Brovarets2014_JBSD_1474, Noguera2004_TCA_318} 
Of these studies, \citerefs{Florian1996_JACS_3010} and \citenum{Noguera2004_TCA_318} used
double-$\zeta$ basis sets and \citeref{Slocombe2021_PCCP_4141} a converged
plane-wave basis, while \citeref{Gorb2004_JACS_10119} extrapolated to the basis-set limit and
\citeref{Brovarets2014_JBSD_1474} used basis sets up to quadruple-$\zeta$.
Our value is larger than the 4.78 kcal/mol  \mbox{def-TZVPP} value of \citeitcomma{Perez2010_JACS_11510} which we attribute to their use of approximate geometries.

\citeit{Hasecke2023_JCTC_8223} obtained a negative reverse barrier of approximately $-1$ kcal/mol for GC upon the addition of NEO-HF corrections to PNO-LCCSD(T) energies, employing classical geometries as in our work.
\citeit{Hasecke2023_JCTC_8223} used the cc-pVTZ electronic basis set, which was not uncontracted on the quantum protons.
As discussed by \citeitcomma{Nikkanen2026_JCP_154113} this can affect the quality of the results.
Yet, the contraction error is confined to regions close to the center of the proton and tends to cancel in energy differences such as the present barrier heights.
Instead, we tentatively explain the difference to our result by the lack of electron--proton correlation in NEO-HF, which leads to proton densities that are too localized.

Our NEO barrier values agree with the forward and reverse barriers corresponding to the rate constants reported by \citeit{Motoki2025_PCCP_8898} that were obtained with the \mbox{aug-cc-pVDZ} basis set.
\citeit{Motoki2025_PCCP_8898} interpreted their results as evidence that NQEs increase the probability of rare tautomer formation.
\citeit{Abrantes2025_PCCP_12550} also arrived at the conclusion that NQEs stabilize rare tautomers as there is a 17.7$\%$ average reduction in their \mbox{6-311++G**} forward barrier.

If we compare the classical results with the HC-NEO results at the pc-3 level, the forward barriers are reduced by $\sim{}35\%$ for both base pairs, while the reverse barriers fall by $\sim{}85\%$ for AT and $\sim{}75\%$ for GC.
These results imply that the rare tautomers are formed more rapidly, but also that they are not persistent when NQEs are accounted for.
In both of these cases the reverse activation barrier is suppressed significantly upon addition of the NQEs.
The reverse barrier values, which can be readily overcome by thermal fluctuations, suggest that the rare tautomers are metastable. 
This observation is in agreement with the findings of \citeitperiod{Perez2010_JACS_11510}

\section{Summary and Conclusion} \label{sec:summary}
We studied the DPT reaction in DNA base pairs at the BO, post-BO, and NEO-DFT levels of theory.
The base pairs normally exist in the amino-keto form.
The rare imino-enol tautomers formed by DPT are hypothesized to cause point mutations in DNA during replication.
This reaction, when studied with conventional BO-based methods, gives a substantial reverse activation barrier, suggesting that the rare tautomers are dynamically stable.
This would imply that they have a sufficient lifetime to cause the DNA damage hypothesized by previous studies.
However, the addition of NQEs reduces both the forward and reverse barriers.
The reduction of the reverse barrier is substantial enough to make them metastable.
The resulting reverse barriers could be overcome by thermal fluctuations, causing the enol tautomers to revert to the keto forms, making it unlikely for the rare tautomers to cause mutation during DNA replication.
We disagree with the conclusions of \citeit{Motoki2025_PCCP_8898} and \citeit{Abrantes2025_PCCP_12550} that NQEs facilitate the DNA mutation, as we found the reverse barrier to be reduced by a larger fraction than the forward barrier.

Important features of NEO are that it does not require the calculation of nuclear Hessians, and it also includes anharmonic NQEs by construction.
Our NEO results are consistent with previous work that incorporated NQEs through CP-PIMD\cite{Perez2010_JACS_11510} and suggests that NQEs play a major role in the DPT reaction in the canonical WC base pairs.
The NEO-HF study of \citeit{Hasecke2023_JCTC_8223} reached the same conclusion, but their reverse barrier came out negative. 
The good agreement found within our study with other established methods for modeling NQEs points out the potential utility of NEO-DFT as an alternative model for studying NQEs in a variety of applications studying proton transfer.

\section*{Acknowledgments}
We thank Fabijan Pavo\v{s}evi{\'c} for involvement in the project at an early stage.
MKB acknowledges the financial support of the Finnish Ministry of Education and Culture through the Quantum Doctoral Education Pilot Program (QDOC VN/3137/2024-OKM-4) and the Research Council of Finland through the Finnish Quantum Flagship project (UH 358878, University of Helsinki).
SL likewise thanks the Research Council of Finland for financial support through project numbers 350282 and 353749.

\section*{Data Availability}
The data that support the findings of this study are available within the article and its supplementary material.

\section*{Supplementary Material Available}
Optimized geometries in \texttt{.xyz} format for the amino-keto and imino-enol forms of AT and GC and their DPT transition state for all calculations reported in this work.

\bibliography{citations}

\end{document}